\documentclass[conference]{IEEEtran}
\IEEEoverridecommandlockouts
\usepackage{cite}
\usepackage{amsmath,amssymb,amsfonts}

\newsavebox{\lblimgbox}
\newcommand{\labeledimg}[3][width=\linewidth]{%
  \sbox{\lblimgbox}{\includegraphics[#1]{#3}}%
  \usebox{\lblimgbox}%
  \llap{\makebox[\wd\lblimgbox][l]{%
    \raisebox{\dimexpr\ht\lblimgbox-\height-2pt\relax}{\hspace{3pt}\textbf{#2}}}}}

\usepackage{graphicx}
\graphicspath{{media/}}
\usepackage{textcomp}
\usepackage{xcolor}
\usepackage{stfloats}
\usepackage[normalem]{ulem}

\begin{document}

\title{Multiplexed Readout of Kinetic Inductance Detectors Based on Red Pitaya FPGA}

\author{
    \IEEEauthorblockN{
    M. G. Gullo\IEEEauthorrefmark{1}\IEEEauthorrefmark{2},
    F. E. Borgarello\IEEEauthorrefmark{1}\IEEEauthorrefmark{2},
    G. Guichal\IEEEauthorrefmark{4},
    G. Fernandez\IEEEauthorrefmark{5},
    L. Bulus\IEEEauthorrefmark{5},
    P. Costanzo\IEEEauthorrefmark{5},
    \\
    H. Pastoriza\IEEEauthorrefmark{2}\IEEEauthorrefmark{3},
    K. J. Ramos\IEEEauthorrefmark{1}\IEEEauthorrefmark{2}\IEEEauthorrefmark{3},
    L. Tosi\IEEEauthorrefmark{1}\IEEEauthorrefmark{2}\IEEEauthorrefmark{3}
    }
    \IEEEauthorblockA{\IEEEauthorrefmark{1}Grupo de Circuitos Cuánticos Bariloche, Centro Atómico Bariloche, CNEA, 8400 San Carlos de Bariloche, Argentina.}
    \IEEEauthorblockA{\IEEEauthorrefmark{2} Instituto Balseiro (Universidad Nacional de Cuyo), Bariloche, Argentina.}
    \IEEEauthorblockA{\IEEEauthorrefmark{3}Instituto de Nanociencia y Nanotecnología, CONICET-CNEA, Argentina.}
    \IEEEauthorblockA{\IEEEauthorrefmark{4}Emtech, Argentina.}
    \IEEEauthorblockA{\IEEEauthorrefmark{5}Departamento de Telecomunicaciones, Universidad Nacional de Cuyo, Bariloche, Argentina.}
}\maketitle

\begin{abstract}
	We present a frequency-division multiplexing (FDM) readout system for an array of microwave kinetic inductance detectors (MKIDs) based on Red Pitaya STEMlab 125-14, a low-cost open-source FPGA platform. The system generates a multi-tone frequency comb at intermediate frequency using direct digital synthesis (DDS) and upconverts it to the microwave regime via I/Q modulation with a local oscillator near 5\,GHz. We demonstrate the readout of a 15-pixel MKID array, fabricated in aluminum with resonance frequencies spanning a 200\,MHz band centered near 5.1\,GHz and quality factors of order $10^5$. The programmable logic implements 16 parallel DDS-based demodulation channels with a boxcar integrator, producing one complex sample per tone every 10\,$\mu$s. The readout is validated against a vector network analyzer (VNA) and tested under 1550\,nm optical illumination in both continuous and pulsed regimes, demonstrating real-time detection of the resonator response and simultaneous multiplexed readout of three pixels.
\end{abstract}


\section{Introduction}\label{intro}
Superconducting detectors have been widely used for more than three decades in particle physics and astrophysics, in applications requiring exceptionally high levels of performance. In particular, microwave kinetic inductance detectors (MKIDs)~\cite{Day2003, Mazin2004, Gao2008t} have been developed for a wide variety of applications spanning multiple wavelength ranges~\cite{day202425, hailey2025characterization, zobrist2019design}, including dark matter searches~\cite{wen2022performance}, neutrino mass experiments~\cite{faverzani2015superconducting}, frequency-multiplexed readout of cryogenic detector arrays~\cite{fruitwala2020second}, and quantum circuits~\cite{foroozani2022dual}.
MKIDs stand out for three key properties: simplicity, scalability, and natural compatibility with frequency-division multiplexing (FDM). Their simplicity stems from requiring only a single patterned layer of superconducting film, with no junctions or additional components. Their scalability and FDM compatibility both follow from their extremely high quality factors, typically of order $10^5$, which allow many narrowband resonators to be densely packed within the bandwidth of a single feedline, with each pixel addressed by a dedicated tone and all channels read out simultaneously. Despite their appeal, the electronics required for FDM readout, typically custom-designed RF hardware~\cite{mchugh2012readout, van2016multiplexed, fruitwala2020second} or high-end digitizers, represent a significant fraction of the total system cost, limiting the accessibility of this technology. Low-cost commercial field-programmable gate array (FPGA) platforms offer an attractive alternative, provided they can meet the bandwidth and real-time processing requirements of multiplexed MKID readout.


In this work, we present a 15-pixel MKID array based on $\lambda/4$ microwave resonators with resonance frequencies ranging from 5.025 to 5.225~GHz, capacitively coupled to a single feedline. We demonstrate the readout of this array using the low-cost FPGA platform Red Pitaya~\cite{redpitaya} combined with I/Q modulation. First, we describe the programmable logic that implements the multiplexing scheme. We then perform a frequency sweep to recover the amplitude and phase of each resonance and compare the results with measurements obtained using a vector network analyzer (VNA). Finally, we characterize the system's response under illumination at the telecom wavelength of 1550~nm, demonstrating real-time detection of the resonator response.

\section{Kinetic Inductance Detectors} \label{mkid}
\begin{figure}[!ht]
	\centering
	\includegraphics[width=\columnwidth]{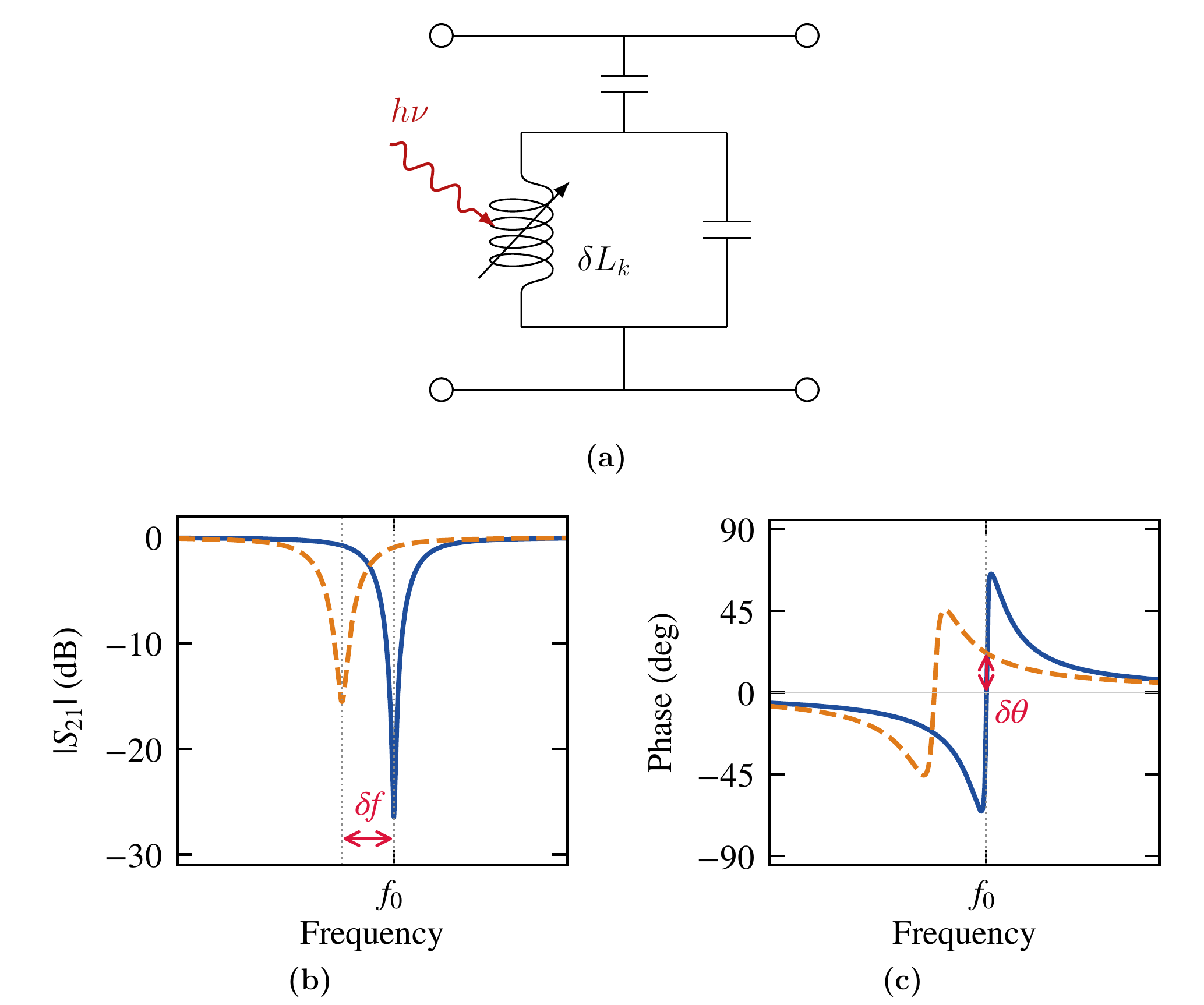}
	\caption{
		Photon detection. (a) Microwave resonant circuit: a parallel LC circuit coupled to a feed-line. The changes of the kinetic inductance $\delta L_k$ due to photon absorption are measured as variations in the amplitude and phase of the signal close to the resonance. (b) and (c) Simulation of the signal amplitude and phase of the transmission coefficient. The quasi-particles produced by the absorption of photons move the resonance frequency $f_0$ ($\delta f$) and change the phase of the microwave probe signal transmitted through the feed-line ($\delta \theta$).
	}
	\label{principle}
\end{figure}

MKIDs are superconducting pair-breaking photon detectors suitable for the sub-millimeter wavelength range, which can be easily integrated into an array of pixels~\cite{Day2003, Mazin2004, Gao2008t}. 
The MKID's working principle relies on the kinetic inductance change $\delta L_k$ induced by the absorption of photons with energy $h\nu > 2\Delta$, where $\Delta$ is the superconducting energy gap. A measurement of $\delta L_k$ is realized by patterning a microwave LC resonator into the superconducting film, with a resonance frequency $f_0 = 1/(2\pi\sqrt{LC})$, where $L = L_g + L_k$ is the total inductance comprising both the geometric and kinetic contributions. The equivalent circuit of an LC resonator capacitively coupled to a feedline for readout is shown in \figurename~\ref{principle}(a). Photon absorption increases $L_k$, thereby enlarging the total inductance of the resonator and shifting the resonance frequency $f_0$ to lower values. The amplitude and phase of a probe signal transmitted through the feedline near the resonance frequency are plotted as blue curves in Figs. \ref{principle}(b) and \ref{principle}(c), respectively. Upon photon absorption (orange curves), the resonance feature broadens and its depth decreases, accompanied by a shift in the phase response.

The operating frequency of an MKID is typically on the order of a few GHz, placing it in the microwave regime. Probing a single resonator requires an electronic readout system capable of generating a tone at the resonator frequency and recording the resulting variations in amplitude and phase upon photon absorption. Furthermore, since MKIDs are fabricated from superconducting materials, they exhibit very large quality factors, typically on the order of $10^5$. This enables the readout of MKID arrays in which multiple resonators with slightly different frequencies are coupled to a single feedline, naturally lending itself to a frequency division multiplexing (FDM) scheme. In this approach, each pixel is addressed by a dedicated tone, and all channels are read out simultaneously. Since all tones must be generated and demodulated in parallel and in real time, FPGAs, with their reconfigurable parallel logic, are an attractive platform for FDM readout.

\section{Readout System for MKIDs}

\begin{figure}[!t]
    \centering
    \includegraphics[width=\columnwidth]{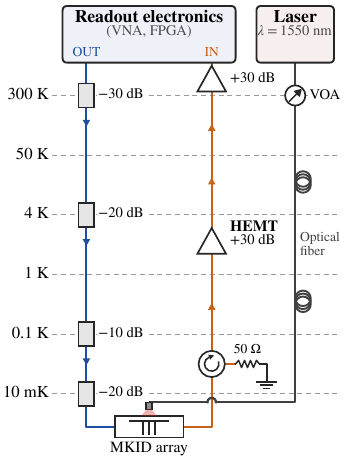}
    \caption{Cryogenic measurement setup. The input line is
    attenuated by 30~dB at room temperature and 50~dB in total across the
    cold stages. The output passes through a circulator at 10~mK and is
    amplified by a HEMT at 4~K and a room-temperature amplifier (+30~dB
    each). A 1550~nm laser, attenuated by a variable optical attenuator
    (VOA), illuminates the array through an optical fiber.}
    \label{fig:cryo_setup}
\end{figure}

\begin{figure}[htpb]
    \centering
    \makebox[\linewidth][l]{\textbf{(a)}}\\[1pt]
    \includegraphics[width=1\linewidth, trim={0 0 0 15px}, clip]{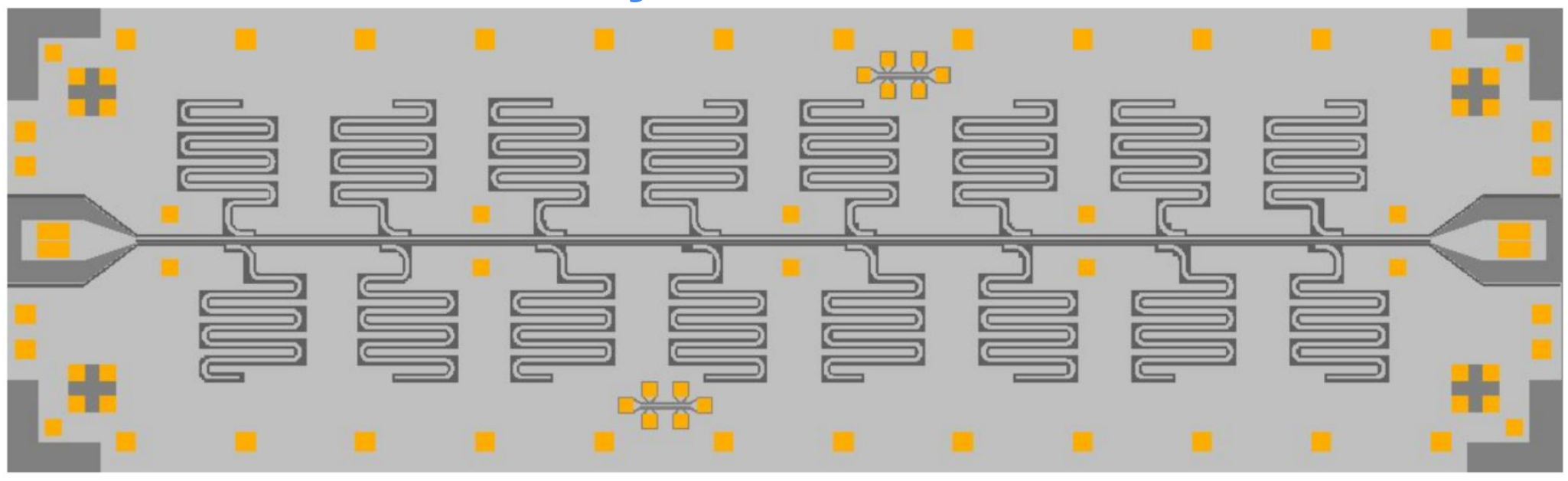}\\[2pt]
    \labeledimg{(b)}{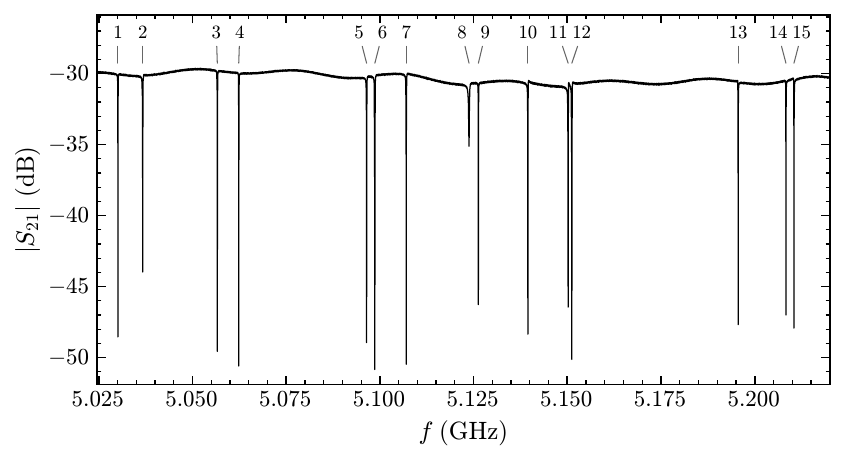}\\[2pt]
    \labeledimg{(c)}{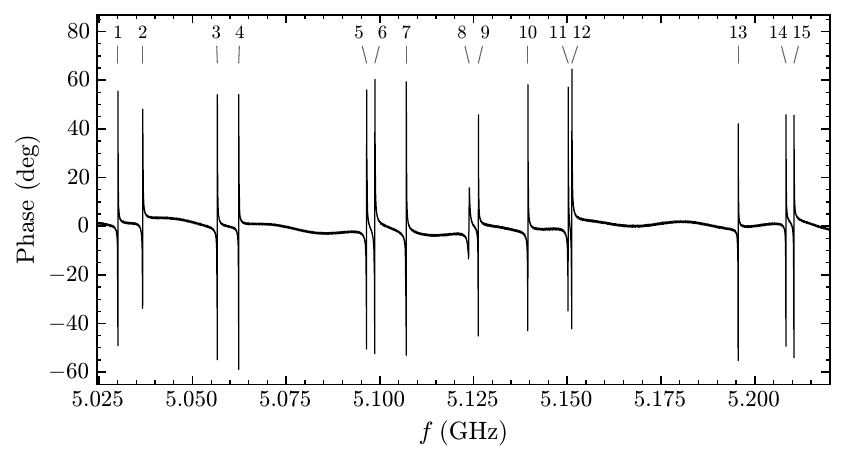}
    \caption{15-pixel MKID array. (a) Device design.
    (b) Amplitude and (c) phase of the transmission coefficient $S_{21}$
    measured through the feedline at 10~mK using a VNA. Fifteen out of
    sixteen resonances are clearly resolved within a 200~MHz band centered
    near 5.1~GHz, with pixel indices labeled at the top of each panel. The
    sixteenth resonator is absent, attributed to a fabrication defect.}
    \label{fig:design-measurements}
\end{figure}

The 15-pixel MKID array is cooled to approximately 10\,mK inside a BlueFors LD-250 dilution refrigerator, whose measurement lines are shown in Fig.~\ref{fig:cryo_setup}. An image of the device under test (DUT) is shown in Fig.~\ref{fig:design-measurements}(a). The input line is attenuated across several temperature stages of the cryostat to suppress thermal noise, and the transmitted signal passes through a circulator at base temperature before being amplified by a high-electron-mobility transistor (HEMT) amplifier at 4\,K and a room-temperature amplifier for the readout. The amplitude and phase of the array's transmission $S_{21}$ are shown in Figs. \ref{fig:design-measurements}(b) and \ref{fig:design-measurements}(c), respectively. A cryogenic fiber optic is also routed into the refrigerator to illuminate the array with 1550\,nm telecom-wavelength photons from a laser source of controlled power. The photon energy at this wavelength, $h\nu \approx 0.8$\,eV, exceeds the pair-breaking threshold $2\Delta$ of the superconductor, allowing the detector response to be characterized under controlled optical illumination.

\begin{figure}[!t]
	\centering
	\includegraphics[width=\columnwidth]{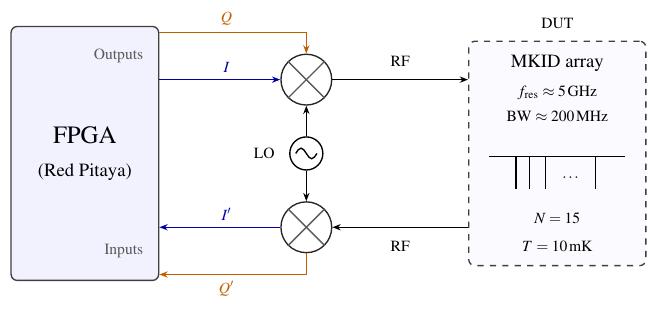}
	\caption{Readout scheme. The FPGA generates the I and Q components of the comb, which are up-converted by an I/Q mixer and sent through the MKID array at 10\,mK. The same LO drives a second I/Q mixer, whose outputs $I'$ and $Q'$ are digitized by the board.}
	\label{fig:lectura}
\end{figure}
\begin{figure*}[!b]
	\centering
	\includegraphics[width=\textwidth]{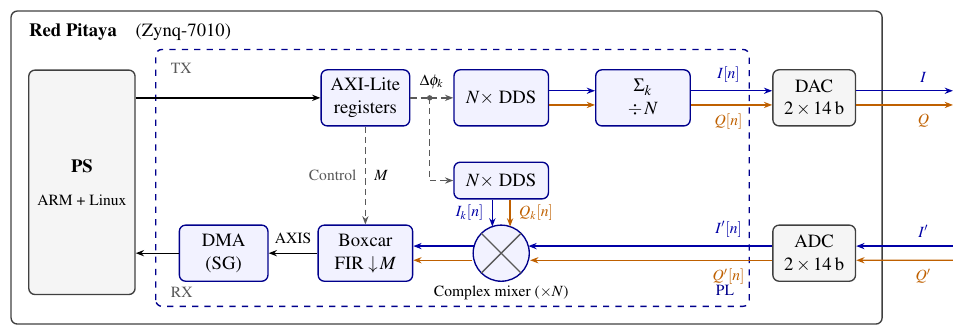}
	\caption{Architecture of the programmable logic of the Red Pitaya. The processing system (PS) writes the tuning words $\Delta\phi_k$ and the integration length $M$ through AXI4-Lite registers. In transmission, the outputs of $N$ DDSs are summed and sent to the DAC. In reception, a second bank of $N$ DDSs, programmed with the same tuning words, provides the reference of each tone; the ADC samples are mixed with these references, integrated over $M$ samples and transferred to the PS by DMA.}
	\label{fig:fpga}
\end{figure*}

We show in Fig.~\ref{fig:lectura} the schematic we used for the heterodyne readout setup. The FPGA Red Pitaya generates the I/Q components of the frequency comb at intermediate frequency and processes the received quadrature components $I'$ and $Q'$. Two I/Q mixers, driven by a shared local oscillator near 5 GHz, perform the upconversion of the probe signal to the microwave regime and its subsequent downconversion after transmission through the MKID array. In this section, we describe each stage of the MKID array readout chain: IF comb generation, upconversion to the microwave regime, transmission through the device, downconversion and digital demodulation to extract the amplitude and phase response of each pixel.
The complete architecture of the programmable logic is summarized in \figurename~\ref{fig:fpga}.

\subsection{FPGA description}

The Red Pitaya is an open-source instrumentation platform based on a Xilinx Zynq-7000 SoC~\cite{redpitaya}, which integrates an FPGA fabric with a dual-core ARM processor running Linux. It is programmable via Vivado~\cite{VivadoSoft} using standard hardware description languages (SystemVerilog and Verilog), and is equipped with dual 14-bit ADCs and dual 14-bit DACs operating at 125 MSPS. Further details on the specifications and hardware characterization of the Red Pitaya platform are provided in~\cite{ramos2023towards,Horacio2021}.


\subsection{Generation of probe signals}\label{sec:gen}


We follow a method based on direct digital synthesis~\cite{JoukoVankka562} to generate the tones of the frequency comb. The implementation uses 32 DDS cores in total: 16 dedicated to tone generation and 16 to demodulation. We note that a single set of 16 DDS cores could in principle serve both purposes. A single DDS adds a fixed phase increment $\Delta\phi_k$ every clock cycle and converts the accumulated phase into I and Q samples. The frequency of the $k$-th tone with a $B_\phi$-bit accumulator is 
\begin{equation}\label{eq:fk}
	f_k = \frac{\Delta\phi_k}{2^{B_\phi}}\, f_{clk},
\end{equation}
where, setting $f_\mathrm{clk} = 125$\,MHz and $B_\phi = 32$ bits, the frequency resolution is $\Delta f = f_{clk}/2^{32} \approx 29$\,mHz. This is well below the resonance linewidth of a single MKID, estimated as $\Delta f_\mathrm{res} \approx 50$\,kHz for $f_0 \sim 5$\,GHz and a loaded quality factor $Q_r \sim 10^5$, enabling precise scanning across each resonance profile in an IF sweep.

The $N$ DDS outputs are summed in a pipelined adder tree and normalized to prevent the accumulated sum from overflowing the DAC range $\pm$1\,V. The resulting in-phase and quadrature components sent to the two DAC channels are 
\begin{align}\label{in}
	I(n) &= \frac{1}{N}\sum_{k=1}^{N} \cos\!\left(2\pi \frac{f_k}{f_{clk}}\, n\right), \\ \label{qu}
	Q(n) &= \frac{1}{N}\sum_{k=1}^{N} \sin\!\left(2\pi \frac{f_k}{f_{clk}}\, n\right),
\end{align}
where $n$ is the sample index. 

The usable IF frequency range is limited by the Nyquist frequency of the DAC, $f_\mathrm{clk}/2 = 62.5$\,MHz, with approximately 50\,MHz of IF bandwidth available in practice.


\subsection{I/Q up- and down-conversion}\label{sec:iq}

The IF tones are up-converted with an I/Q mixer (Marki MMIQ-0416LS) and one local oscillator. The two DAC outputs, $I(n)$ and $Q(n)$ from (\ref{in}) and (\ref{qu}), drive the I and Q ports of the mixer, which multiplies them by the in-phase and quadrature components of the LO at $f_{LO}$. The resulting RF signal is
\begin{equation}\label{eq:rf}
\begin{split}
	s_{RF}(t) &= I(t)\cos(2\pi f_{LO} t) - Q(t)\sin(2\pi f_{LO} t) \\
	&= \frac{1}{N}\sum_{k=1}^{N}\cos\!\left[2\pi (f_{LO}+f_k)\, t\right],
\end{split}
\end{equation}
so each tone is placed at $f_{LO}+f_k$, while the image at $f_{LO}-f_k$ is cancelled by the I/Q modulation scheme. In practice, the amplitude and phase imbalances between the I and Q paths of the mixer leave a residual image sideband, which is suppressed by about 20\,dB in our setup.

After transmission through the MKID array, each tone carries the response of its corresponding resonator, 
\begin{equation}\label{eq:sout}
	s_{out}(t) = \frac{1}{N}\sum_{k=1}^{N}A'_k\cos\!\left[2\pi (f_{LO}+f_k)\, t+\theta'_k\right],
\end{equation}
where $A'_k$ and $\theta'_k$ are the amplitude and phase imposed by the $k$-th resonator, which change after photon absorption. The second I/Q mixer down-converts $s_{out}(t)$ with the same LO, and its outputs $I'(t)$ and $Q'(t)$ are digitized by the two ADC channels of the board. Using the same LO for both conversions keeps the phase relation between the transmitted and received tones well defined.

\subsection{Demodulation and acquisition}\label{sec:acq} 
This process performs digital demodulation, translating each tone from its intermediate frequency down to DC in order to extract the amplitude $A'_k$ and phase $\theta'_k$ of each resonator response. The ADC outputs $I'(n)$ and $Q'(n)$ are multiplied by the reference signals of the remaining 16 DDS cores, each clocked at $f_\mathrm{clk}$ and programmed with the same tuning word $\Delta\phi_k$ as the corresponding transmit tone, described in Sec.~\ref{sec:gen}. Since the reference and the received tone share exactly the same frequency, this operation is analogous to digital lock-in detection: each channel selectively extracts the amplitude and phase of its assigned tone while rejecting all others. With $\omega_k = 2\pi f_k/f_{clk}$, each channel computes four products and combines them as:


\begin{align}\label{eq:ddc}
	I_k(n) &= I'(n)\cos(\omega_k n) + Q'(n)\sin(\omega_k n), \\
	Q_k(n) &= Q'(n)\cos(\omega_k n) - I'(n)\sin(\omega_k n),
\end{align}
which are the real and imaginary parts of $[I'(n)+jQ'(n)]\,e^{-j\omega_k n}$. The $k$-th tone is translated to DC, while the other tones and the residual image of the mixer are left at nonzero frequencies. The phase difference between each reference and its received tone, which includes the delay of the RF chain and the relative phase of the two DDS banks, remains constant during a measurement and is removed in post-processing by rotating each channel so that its mean phase is zero.

We now describe the real-time data acquisition. The demodulated samples of each channel are accumulated over a window of $M$ samples, after which the accumulator is reset. This boxcar integration acts as a low-pass filter with nulls at multiples of
$f_{clk}/M$, which strongly attenuates the components left at
nonzero frequency, and decimates the data stream by a factor of $M$. The choice of $M$ involves a trade-off between time resolution and noise rejection: a larger $M$ reduces the noise bandwidth but increases the integration time, which must remain well below the detector recovery time to avoid missing events. With $M = 1250$ and $f_\mathrm{clk} = 125$\,MHz, one complex sample $(I_k, Q_k)$ is produced per tone every $10\,\mu$s, well below the quasiparticle recovery time of the MKIDs, ensuring that no detector event is missed. The 16 complex samples of each integration window, totaling 128 bytes, are packed into an AXI4-Stream frame and transferred to the DDR memory of the processing system via an AXI DMA controller operating in scatter-gather mode, enabling continuous, gap-free acquisition. The demodulator requires 64 multipliers, occupying 64 of the 80 DSP slices available on the Zynq-7010 and leaving the remaining 16 slices free for auxiliary logic.

\section{Results}\label{sec:results}

\subsection{Comparison with the VNA}
\begin{figure}[!t]
	\centering
	\includegraphics[width=\columnwidth]{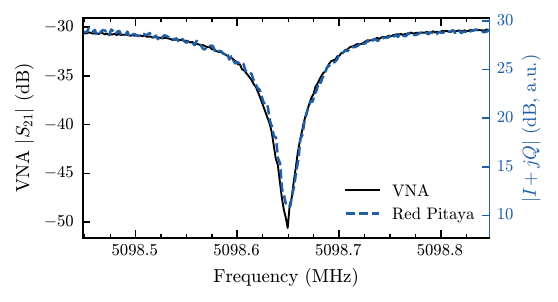}
	\caption{Resonator at 5098.6\,MHz measured with the VNA ($|S_{21}|$, solid line, left axis) and with the Red Pitaya ($|I+jQ|$ in arbitrary units, dashed line, right axis).}
	\label{fig:vna}
\end{figure}

As a validation of the readout scheme, the transmission of each resonator was measured with the Red Pitaya and compared against a VNA reference. The VNA measurement is plotted in \figurename~\ref{fig:vna} as a solid line and the Red Pitaya measurement as a dashed line. Since the Red Pitaya measures the demodulated signal $I+jQ$ rather than $S_{21}$, its amplitude is shown in arbitrary units. In the heterodyne readout, for each resonance, the LO was placed below the resonance frequency and a single IF tone was swept from 250 to 650\,kHz in 200 steps of approximately 2\,kHz. In this first measurement, the tone was generated by the FPGA, while the ADC samples were stored and demodulated offline by multiplying them by a complex reference at the tone frequency and averaging, the same operation that the programmable logic performs in real time (Sec.~\ref{sec:acq}). 
The Red Pitaya resolves all 15 resonances observed with the VNA (see \figurename~\ref{fig:design-measurements}), and \figurename~\ref{fig:vna} shows that, for a single resonator, both instruments recover the same resonance line shape, validating the heterodyne readout chain.

\subsection{Illumination measurements}

We now focus on the response of three MKIDs upon irradiation with 1550\,nm photons delivered through the cryogenic optical fiber. We consider two illumination regimes. First, we characterize each pixel individually under continuous irradiation with the photon flux held constant throughout the measurement. Second, we modulate the laser and monitor the simultaneous response of three MKIDs, demonstrating the capability of the FDM scheme to read out multiple pixels concurrently within the available IF bandwidth.

We select resonators \#5, \#6, and \#7  in \figurename~\ref{fig:design-measurements}, on account of their high quality factors and close frequency spacing, which allows the three of them to be read with a single LO within the available IF bandwidth. We note that, after installing the cryogenic optical fiber, the additional heat load shifted the resonance frequencies by about 14\,MHz toward lower values, settling at 5082.2\,MHz, 5084.9\,MHz, and 5091.4\,MHz, respectively.

\begin{figure}[!t]
    \centering
    \labeledimg[width=\columnwidth]{(a)}{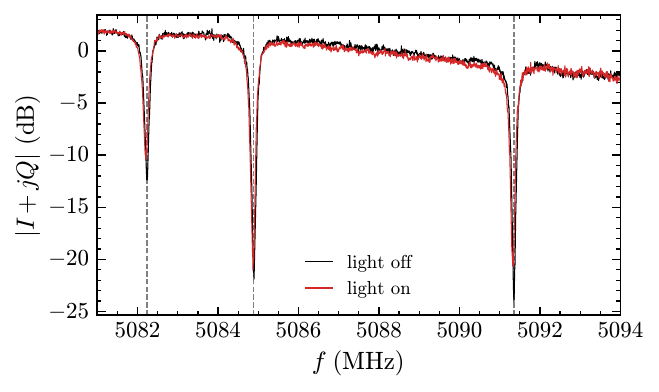}\\[2pt]
    \labeledimg[width=\columnwidth]{(b)}{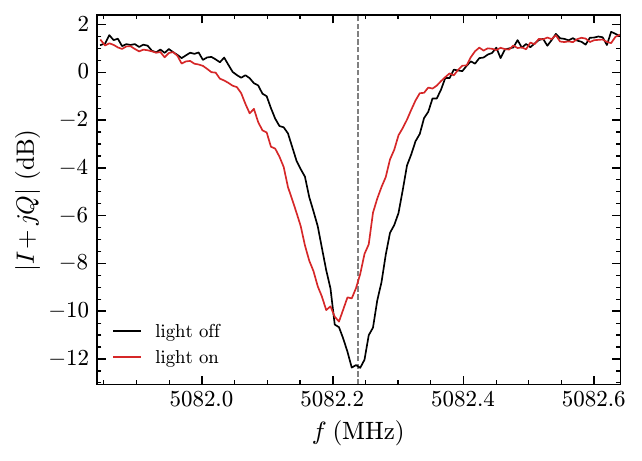}
    \caption{Amplitude of the demodulated signal $|I+jQ|$ measured with the Red Pitaya in the dark (light off) and under constant 1550\,nm illumination (light on), in dB relative to the off-resonance level without illumination. (a) The three multiplexed resonators. (b) Zoom on resonator 5. Dashed vertical lines: readout tone frequencies (LO at 5080\,MHz).}
    \label{fig:light_shift}
\end{figure}

The response of the three resonators under continuous irradiation is shown in \figurename~\ref{fig:light_shift}(a). The LO was set to 5080\,MHz and the IF was swept from 1 to 14\,MHz in 2000 steps. The black curve shows the response before illumination and the red curve after the optical source was turned on. Figure~\ref{fig:light_shift}(b) shows a zoom on resonator \#5. Upon irradiation, the resonance shifts to lower frequency and broadens, both signatures of the increased kinetic inductance and enhanced quasiparticle density induced by photon absorption.

\subsection{Multiplexed readout}\label{sec:mux}

\begin{figure}[!t]
    \centering
    \setlength{\unitlength}{\dimexpr\columnwidth/252\relax}%
    \begin{picture}(252,360)
      \put(0,0){\includegraphics[width=\columnwidth]{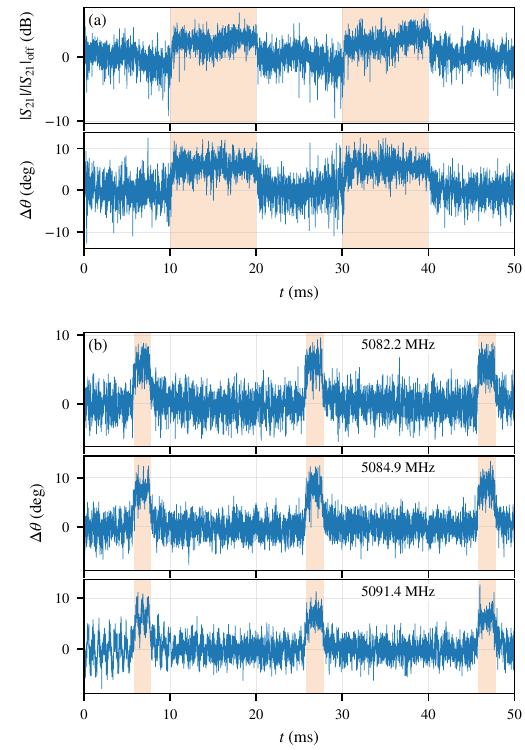}}
      \put(4,300){\textcolor{white}{\rule{16\unitlength}{58\unitlength}}}
      \put(12.6,330){\makebox(0,0){\rotatebox{90}{\footnotesize $|I+jQ|$ (dB)}}}
    \end{picture}
    \caption{Real-time response to 1550\,nm light, with one sample every 10\,$\mu$s. (a) Amplitude $|I+jQ|$, normalized to its value without illumination, and phase of a single tone on resonator \#5 in a single acquisition, with the laser switched on and off at 50\,Hz with a 50\,\% duty cycle. (b) Phase of the three tones read simultaneously in a single acquisition, with the laser on during 2\,ms in each 20\,ms period. Shaded regions: light on. In both panels, an interference line at 1.5\,kHz and its harmonics were removed with notch filters.}
    \label{fig:mux}
\end{figure}

We now present the real-time response of the detectors under pulsed illumination, with the LO and IF tone set to the resonance frequency of each pixel. We remark that no synchronization was established between the laser trigger and the FPGA acquisition. The I/Q time stream of each tone, fixed at the resonant frequency under no illumination, was recorded using the on-board demodulation with an integration window of $M = 1250$, yielding one complex sample every 10\,$\mu$s.

The response of resonator \#5 alone, with the laser modulated by a 50\,Hz square wave at 50\,\% duty cycle, is shown in \figurename~\ref{fig:mux}(a). While the light is on, the tone is pulled off resonance, causing the transmitted amplitude to increase by approximately 3\,dB and the phase to shift by approximately 6 degrees. The steps are visible in a single acquisition, without averaging.

Finally, \figurename~\ref{fig:mux}(b) shows the phase response of the three pixels, acquired simultaneously in a single acquisition, with the laser on during 2\,ms in each 20\,ms period. The phase of each tone is shown relative to its value under no illumination. The three pixels respond to every light pulse with phase steps of 5 to 7 degrees, clearly above the noise level of about 2 degrees, and the phase returns to its original value when the laser is switched off. For resonator \#5, the step is comparable to that of the single-tone measurement, so multiplexing does not degrade the response.

\section{Conclusions}
We have demonstrated a complete FDM readout chain for a 15-pixel MKID array using the Red Pitaya FPGA platform. The programmable logic implements tone generation via direct digital synthesis, achieving a frequency resolution of $\Delta f \approx 29$\,mHz (well below the resonance linewidth of the detectors) and a per-channel demodulation with a time resolution of 10\,$\mu$s. The readout was validated by comparison with a VNA, confirming that both instruments recover the same resonance line shape. Under continuous 1550\,nm illumination, the expected resonance frequency shift and broadening due to increased quasiparticle density were clearly observed. In pulsed mode, the real-time phase response of three pixels was acquired simultaneously within the available IF bandwidth, with phase steps of 5 to 7 degrees consistent with the single-pixel measurements, confirming that multiplexing does not degrade the per-pixel response. These results establish the Red Pitaya as a viable low-cost platform for multiplexed MKID readout, opening a path toward larger arrays and more demanding applications in astrophysics and particle physics.
\bibliographystyle{IEEEtran}
\bibliography{IEEEabrv, library, mybib, mybooks}

\end{document}